\documentclass[11pt]{article}

\usepackage[T1]{fontenc}
\usepackage[utf8]{inputenc}
\usepackage{lmodern}
\usepackage{amsmath,amssymb,amsthm,mathtools}
\usepackage{hyperref}
\usepackage{geometry}
\usepackage{enumitem}
\usepackage{xcolor}
\usepackage{graphicx}
\usepackage{caption}
\usepackage{subcaption}

\newcommand{\dd}{\mathrm{d}}

\newcommand{\cA}{\mathcal A}
\newcommand{\cR}{{\cal R}}
\newcommand{\cD}{\mathcal D}
\newcommand{\cT}{\mathcal T}
\newcommand{\cS}{\mathcal S}

\newcommand{\ID}{I(\cD\!:\!\cD)}
\newcommand{\IT}{I(\cD\!:\!\cT)}
\newcommand{\IS}{I(\cD\!:\!\cS)}

\newcommand{\cW}{\mathcal W}

\newcommand{\nmax}{n_{\rm max}}

\hypersetup{colorlinks=true,linkcolor=blue,citecolor=blue,urlcolor=blue}
\numberwithin{equation}{section}

\definecolor{cD}{HTML}{2B6CB0}   
\definecolor{cV}{HTML}{D9822B}   
\definecolor{cH}{HTML}{1B9E77}   

\renewcommand{\title}[1]{\vbox{\center\LARGE{#1}}\vspace{5mm}}
\renewcommand{\author}[1]{\vbox{\center#1}\vspace{5mm}}
\newcommand{\address}[1]{\vbox{\center\footnotesize\em#1}}
\newcommand{\email}[1]{\vbox{\noindent\footnotesize\tt#1}\vspace{5mm}}

\begin{document}

\begin{titlepage}

\begin{center} 

\hfill \\
\hfill \\
\vskip 1cm

\title{Spacetime mutual information for generalized free fields}

\author{Raúl E. Arias$^{a \,*}$, Marina Huerta$^{b\,\dagger}$ and Pedro J. Martinez$^{a\,\ddagger}$}

\vskip1em

\address{ \it $^{a}$ 
Instituto de Física La Plata - CONICET, \\ 
La Plata, C.C. 67, 1900, Argentina\\

\vspace{0.7em}

$^{b}$Centro Atómico Bariloche and CONICET ,\\
Instituto Balseiro, UNCuyo and CNEA,\\  S.C. de Bariloche, Río Negro, R8402AGP, Argentina \\

}
\vskip10mm

\begin{abstract}
Generalized free fields (GFFs) with a continuous spectral density have no local stress
tensor, and while the timelike tube theorem holds for them, the time-slice property fails. We quantify this failure using
Sorkin's prescription for spacetime entanglement entropy to compute mutual information directly from spacetime correlators
of conformal scalar and Dirac GFFs in $1+1$ dimensions. A timelike lens recovers the
mutual information of its parent diamond as the cutoff is raised, as required
by the timelike tube theorem. A spacelike lens with half the parent diamond's spacetime volume contains a full Cauchy interval of the
diamond but retains only part of its long-distance mutual information.
For the conformal scalar GFF this fraction is about $60\%$ at $\Delta=1/2$, and we obtain the mutual information as a function of the cross-ratio, reproducing the known long-distance coefficient and, near contact, the divergence predicted holographically.
For the Dirac GFF of dimension $1/2+\nu$ the fraction is about $56\%$ at $\nu=1/4$; the
long-distance mutual information of thin lenses is consistent with a $\rho^{2\nu}$
suppression, where $\rho$ is the relative temporal thickness, and the deficit vanishes at
the unitarity bound $\nu=0$, where the field is free.
\end{abstract}
\end{center}

\vfill

\email{$^{*}$ rarias@fisica.unlp.edu.ar\\$^{\dagger}$ marina.huerta@ib.edu.ar \\$^{\ddagger}$ martinezp@fisica.unlp.edu.ar}

\end{titlepage}

\newpage

\tableofcontents

\section{Introduction}
\label{sec:intro}
Quantum information measures have become powerful tools for studying quantum field theory (QFT), shedding light on fundamental properties that are difficult to access by conventional means \cite{CalabreseCardy,CasiniHuertaLectures,CasiniHuertaReview}. At the same time, computing these quantities in non-standard field theories that lack a conventional Lagrangian or canonical formulation remains a major challenge. In this work, we address this problem by determining the mutual information (MI) of spacelike-separated regions in a class of non-local theories known as generalized free fields (GFFs).

Unlike standard Lagrangian field theories, GFFs are specified directly via their spacetime correlation functions. Their defining characteristic among Wightman fields is that the commutator is a \(c\)-number, just as for ordinary free fields, so all higher-point correlators factorize into products of two point functions via Wick's theorem. Historically, GFFs have played an important role in axiomatic QFT \cite{GreenbergGFF,licht1965generalized,licht1961two,baumann1975field}, serving as tractable models for examining the consistency of quantum field theoretic postulates \cite{yngvason1994note,Doplicher:1984zz,haag1962postulates}. As effective descriptions, they emerge naturally in the large-$N$ limit of vector and matrix theories \cite{coleman1988aspects}, where connected higher point correlators of invariant operators are suppressed relative to their two-point functions. This mechanism is central to holography, where GFFs describe the low-energy sector of single trace operators in the large $N$ limit and are dual to free fields propagating in Anti-de Sitter (AdS) space \cite{maldacena1999large,witten1998anti,DuetschRehren}.

For a real scalar GFF in the Minkowski vacuum, the two point function admits the K\"all\'en-Lehmann spectral decomposition
\begin{equation}
 W(X,Y)=\langle\Omega|\phi(X)\phi(Y)|\Omega\rangle
 =\int_0^\infty\dd s\,\varrho(s)W_{\sqrt{s}}(X,Y),\qquad \varrho(s)\geq0,
 \label{eq:WD}
\end{equation}
where \(W_m\) denotes the free scalar Wightman function of mass \(m\), and \(\varrho(s)\) is a non-negative spectral measure growing at most polynomially at large \(s\). Higher correlators follow from Wick's theorem, and the commutator is 
\(i\Delta(X,Y)\equiv W(X,Y)-W(Y,X)\). The same structure generalizes to fermions and to fields of higher spin, with the two-point function determining the higher correlators through Wick's theorem and the (anti)commutator being a \(c\)-number. 

A distinctive feature of GFFs, relevant to the information measures we study here, is that when the spectral density is continuous they satisfy no equation of motion of finite order. Moreover, these theories possess no local stress tensor, and, the time-slice axiom fails: operators smeared in a neighborhood of a Cauchy surface do not exhaust the algebra of the theory. In addition, for a GFF, even for causally complete regions, there is in general an ambiguity in the algebra associated with a region, which, when a holographic dual is available, can be nicely interpreted geometrically in terms of distinct bulk regions as discussed in \cite{BenedettiCasiniMartinez}.  

The time-slice axiom failure, in turn, limits the standard toolbox for entanglement entropy calculations.
The absence of a local action makes the replica trick unavailable, the absence of a Hamiltonian density prevents organizing the entropy through a canonical energy decomposition, and the standard Gaussian methods require canonical variables on a chosen Cauchy slice, which is precisely what the failure of the time-slice axiom calls into question. 
To bypass these obstructions, we use here a method developed in a previous paper~\cite{AHM2026} where the Sorkin prescription \cite{SorkinEntropy,SaravaniSorkinYazdi, JonesYazdi}, which works directly with spacetime regions rather than Cauchy surfaces, is revisited.
In \cite{AHM2026}, we developed a finite-basis implementation of
the Sorkin prescription and applied it to local free theories in two dimensions. We stress that this covariant framework, built directly from $W(X,Y)$ and $i\Delta(X,Y)$, provides, to our knowledge, the only practical approach currently available to compute the MI or entanglement entropy (EE) of general GFFs. In fact, to the best of our knowledge, these are the first calculations of the MI of GFFs performed directly in the boundary theory, without relying on a holographic dual bulk entropy as an intermediate step.
In connection to the ambiguity in the algebra choice mentioned before, we note that the Sorkin prescription fixes the algebra to the additive algebra selected by the correlator; from the holographic perspective, this corresponds to the causal wedge algebra \cite{RehrenAlgebraicHolography,DuetschRehren}. 

Our calculations focus on two structural properties of the theory. The first is the timelike tube theorem \cite{WittenAlgebras}, which relates the algebra \(\mathcal{A}(U)\) associated with a spacetime region \(U\) to the algebra associated with its timelike envelope \(E(U)\), defined as the region swept out by timelike curves obtained by deforming curves in \(U\) while keeping their endpoints fixed. Under the usual spectrum and analyticity assumptions, the theorem implies that \(\mathcal{A}(U)=\mathcal{A}(E(U))\). Its application does not require a local stress tensor, so the theorem holds for GFFs as well. Therefore, comparing the MI of regions related by the theorem  provides an explicit test of it. The second is the time-slice property, which, as mentioned before, states that a neighborhood of a Cauchy surface generates the algebra of its domain of dependence. This property holds for the local free fields studied in Ref.~\cite{AHM2026}, but fails for the conformal GFFs considered here. Again, the MI of regions that would be equivalent under this property, provides an explicit check of its failure.

Concretely, we study two examples in \(1+1\) dimensions: a conformal scalar, and a conformal Dirac GFF. Previous results for these theories, obtained from the holographic perspective \cite{BenedettiCasiniMartinez}, allow us to check our calculations whenever possible. For each theory, we compare the MI between two diamonds, and that of a diamond with a spacelike or timelike lens, which will be properly defined below. In all examples, the timelike lens results approach those of the diamonds as the cutoff is increased, as required by the timelike tube theorem. The spacelike lens, although it contains a full Cauchy interval, retains a finite deficit with respect to the diamond results. This provides a direct information theoretic test of the failure of the time slice axiom for GFFs. Notably, for the fermion, varying the scaling dimension of the field allows us to track how the time slice axiom is restored in the free field limit. 

As for the asymptotic behavior, at large separation we recover the known universal coefficients for the two conformal models, which are also accessible through conformal and modular-flow methods
\cite{CardyMI,AgonFaulkner,CasiniTesteTorroba-MI,AgonCasiniGursoyPlanas}. These results
provide important benchmarks for the values obtained here from boundary correlators directly.

Since the MI between two regions is constructed from the entanglement entropies of the individual regions and their union, our calculation also yields the single region entropy as an intermediate step. For the conformal models it grows linearly with the polynomial cutoff, as a volume law suggests, although its coefficients depend on the truncation. The volume law itself appears in the MI near contact, where our results are consistent with the holographic predictions.

The paper is organized as follows. In Sec.~\ref{sec:setup} we review the method and introduce the spacetime regions of interest. Secs.~\ref{sec:scalar}, \ref{sec:fermion} contain the examples and discuss their physics. We conclude in Sec.~\ref{sec:discussion} with discussion and future work.

\section{Method and spacetime algebras}
\label{sec:setup}

In this section we review the essential aspects of Sorkin's spacetime formulation of the entropy of Gaussian theories \cite{SorkinEntropy,SaravaniSorkinYazdi} and of the finite-basis implementation developed in \cite{AHM2026}, to which we refer the reader for further details. We then introduce the spacetime regions studied in this work and the algebras attached to them.

\subsection{Sorkin's method for Gaussian theories}
\label{sec:sorkin}

We consider theories whose state is completely determined by the two-point function, i.e.\ all connected $n$-point functions with $n>2$ vanish and higher correlators follow from Wick's theorem. Throughout this work the state under consideration is the Poincaré invariant vacuum. Free fields are the simplest example, but the GFFs defined by \eqref{eq:WD} form a much broader family with the same property. The commutator (anti-commutator) is the $c$-number Pauli-Jordan kernel $i\Delta(X,Y)=W(X,Y)\pm W(Y,X)$ for bosons $(-)$ and fermions $(+)$. 
Sorkin's prescription for the entanglement entropy (EE) of the additive algebra of a spacetime region $\cR$ is
\begin{equation}
S(\cR)=\begin{cases}
    \sum_\lambda\lambda\ln|\lambda| & \text{bosons,} \\
    -\sum_\lambda\left[\lambda\ln\lambda+(1-\lambda)\ln(1-\lambda)\right] & \text{fermions,}
\end{cases}
\label{Entropy-Sorkin}
\end{equation}
where $\lambda$, are the eigenvalues of the generalized eigenvalue problem
\begin{equation}
\int_\cR dV_Y\,W(X,Y)f_\lambda(Y)
=\lambda\int_\cR dV_Y\,i\Delta(X,Y)f_\lambda(Y),
\qquad X\in \cR,
\label{EV-Sorkin-Problem}
\end{equation}
For bosons, the eigenvalues come in pairs $(\lambda,1-\lambda)$ with $\lambda\geq1$, one pair per canonical degree of freedom, and both members enter the sum. As shown in \cite{SorkinEntropy}, \eqref{Entropy-Sorkin} is then the von Neumann entropy of the reduced Gaussian state, written directly in terms of spacetime correlators. Since $i\Delta$ restricted to $\cR$ is in general not invertible, \eqref{EV-Sorkin-Problem} is understood on the quotient of the space of smearing functions by its kernel, or equivalently on its image. 

The entropy \eqref{Entropy-Sorkin} is UV divergent in QFT, and we do not regard it as a physical quantity on its own. It is, however, the building block of UV-finite information measures \cite{CasiniHuertaReview,CasiniHuertaLectures}. Our main observable is the mutual information (MI) between two spacelike separated regions,
\begin{equation}
 I({\cal A}\!:\!{\cal B})=S({\cal A})+S({\cal B})-S({\cal A}\cup {\cal B}),
 \label{eq:MI}
\end{equation}
where ${\cal A}$ and ${\cal B}$ denote the additive algebras of the two regions. Since the regions are spacelike separated, these algebras commute (anticommute) for bosons (fermions), and the UV divergences cancel in \eqref{eq:MI} as long as the regions do not touch. 

\subsection{Regions and algebras}
\label{sec:geometry}

\begin{figure}[t!]
\centering
\includegraphics[width=0.9\textwidth]{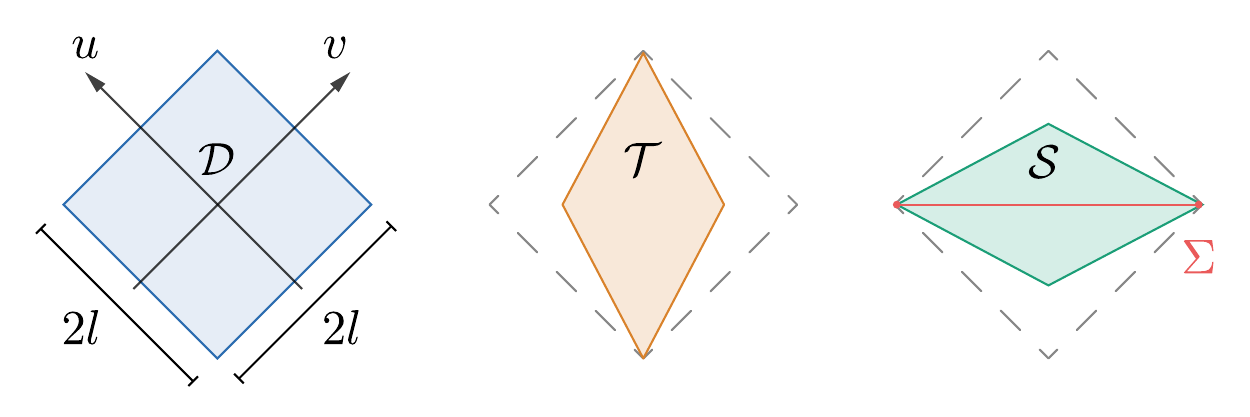}
\caption{The three regions of \eqref{eq:regions} at $\rho=1/2$, with the parent diamond $\cD$ in dashed lines. The timelike lens $\cT$ contains the timelike segment joining the tips of $\cD$, whose deformations sweep $\cD$. The spacelike lens $\cS$ contains the Cauchy interval $\Sigma$ of $\cD$ (red), but no timelike curve joining its tips.}
\label{fig:geometry1}
\end{figure}

We work in $1+1$ Minkowski space with null coordinates $\sqrt2\,u=t-x$, $\sqrt2\,v=t+x$, and consider the three regions, see Fig.~\ref{fig:geometry1},
\begin{equation}
\cD=\{|t|+|x|<\sqrt 2\, l\},\quad
\cT=\Big\{|t|+\frac{|x|}{\rho}<\sqrt 2\, l\Big\},\quad
\cS=\Big\{\frac{|t|}{\rho}+|x|<\sqrt 2\, l\Big\},\qquad 0<\rho\leq1,
\label{eq:regions}
\end{equation}
which we call the diamond, the timelike lens and the spacelike lens, respectively. In null coordinates $\cD=\{|u|<l,\,|v|<l\}$. Both lenses are contained in $\cD$, have spacetime volume $4\,\rho\,l^2$ and coincide with $\cD$ at $\rho=1$. All our computations use $\rho=1/2$, except in Fig.~\ref{fig:fermion-limits}a, where $\rho$ is varied. When a region is centered at $x_0\neq0$ we replace $x\to x-x_0$ and keep the same name.

The two lenses probe different properties. The timelike lens keeps the top and bottom tips of $\cD$ and contains the timelike segment that joins them. Deforming this segment with fixed endpoints sweeps the whole diamond, so its timelike envelope is $E(\cT)=\cD$. The spacelike lens instead contains the full Cauchy interval $\Sigma=\{t=0,\ |x|<\sqrt2\,l\}$ of $\cD$, so that $\cD$ is its domain of dependence. However, it contains no timelike curve joining the tips of $\cD$, and its timelike envelope is $\cS$ itself. 

We stress that by restricting the correlators to a region, the Sorkin prescription computes the entropy of its additive algebra, i.e.\ the algebra generated by the local fields smeared inside it. 
For the free fields of \cite{AHM2026}, which have local equations of motion and a local
stress tensor, the time-slice property makes the algebra of a region depend only on its
causal completion, so that, for example, ${\cal A}(\cS)={\cal A}(\cD)$. For GFFs this is no
longer the case: the time-slice property fails \cite{Garber}, and in general
${\cal A}(\cS)\subsetneq{\cal A}(\cD)$ \cite{DuetschRehren}.

This is especially important in comparing our results with holographic computations such as \cite{BenedettiCasiniMartinez}. Even for a GFF, the algebra of a single diamond is unique. This is represented in the bulk as the fact that the entanglement and causal wedges for a single boundary diamond coincide. However, even the simplest GFF MI computation in this work $\ID$ involves entropy of a union of diamonds, which admits more than one algebra. This is manifest in the bulk by the very well known fact that the EE of two disconnected intervals has two competing saddles. Throughout this work all algebras are additive and we label them by their regions, e.g.\ $\IS$ is the MI between the additive algebras of $\cD$ and $\cS$. As explained in \cite{BenedettiCasiniMartinez}, the additive algebra is always a connected saddle in the bulk. Other choices of algebra are possible, but we do not study them in this paper.

\begin{figure}[t!]
\centering
\includegraphics[width=0.9\textwidth]{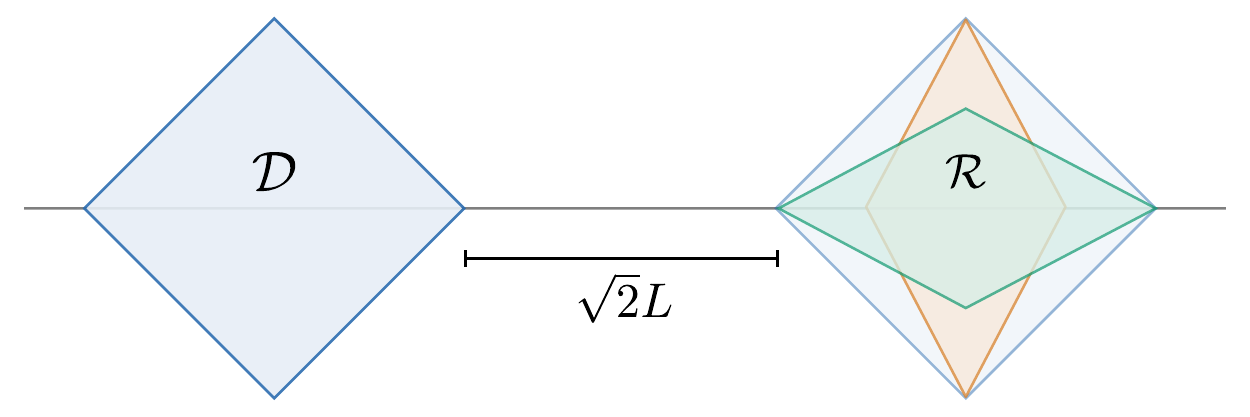}
\caption{Configuration for the MI computations: a diamond $\cD$ and a region $\cR\in\{\cD,\cT,\cS\}$, centered at a distance $2\sqrt2\,L$. The cross ratio \eqref{eq:eta} is that of the two parent diamonds.}
\label{fig:geometry2}
\end{figure}

We compute the MI between two spacelike separated regions in the configuration of Fig.~\ref{fig:geometry2}: one of them is always a diamond, and the other, $\cR\in\{\cD,\cT,\cS\}$, is centered at a distance $2\sqrt2\,L$ from it. We characterize the separation by the cross ratio of the two parent diamonds,
\begin{equation}
 \eta=\frac{(x_2-x_1)(x_4-x_3)}{(x_3-x_1)(x_4-x_2)}=\frac{l^2}{L^2}\in(0,1),
 \label{eq:eta}
\end{equation}
where $x_1<x_2<x_3<x_4$ are the endpoints of the two diamonds at $t=0$. Large separation corresponds to $\eta\to0^+$ and contact to $\eta\to1^-$. In a CFT the MI of two diamonds depends only on $\eta$. For $\cS$, whose section at $t=0$ is that of its parent diamond, $\eta$ is also the cross ratio of the regions themselves. For $\cT$ it is not, but $\eta$ remains a convenient measure of the separation, and it is the natural variable for comparing $\IT$ and $\IS$ with $\ID$.

These regions allow us to test two different properties of the algebras. The timelike tube theorem \cite{BorchersTube,ArakiTube,StrohmaierWittenTube,WittenAlgebras} states that the algebra of a region coincides with that of its timelike envelope. It relies on the spectrum condition and analyticity, not on the existence of a local stress tensor, so it applies to GFFs and gives $\cA(\cT)=\cA(\cD)$. The time-slice property would instead give $\cA(\cS)=\cA(\cD)$, since $\cS$ contains a Cauchy surface of $\cD$. This is the case for the free fields studied in \cite{AHM2026}, but the time-slice property fails for GFFs with a continuous spectral density \cite{Garber,DuetschRehren,BenedettiCasiniMartinez}. For GFFs we therefore expect
\begin{equation}
 \cA(\cT)=\cA(\cD),\qquad \cA(\cS)\subsetneq\cA(\cD).
 \label{eq:tube-alg}
\end{equation}
Since the MI is monotonic under inclusions of algebras, this implies
\begin{equation}
 \ID=\IT\geq\IS.
 \label{eq:tube-MI}
\end{equation}
The equality is a direct test of the timelike tube theorem. The inequality is most useful in the opposite direction: if the time-slice property held, it would be an equality, so a strict $\IS<\ID$ in the continuum limit shows that $\cA(\cS)\subsetneq\cA(\cD)$, i.e.\ that the algebra of the diamond is not
generated near its Cauchy surface. We find this strict inequality in all our examples. For the free fields of \cite{AHM2026}, instead, regions containing Cauchy data of $\cD$, such as the half-diamond, give the same MI as $\cD$.

To our knowledge, Sorkin's prescription is the only available method that computes information measures of a GFF directly from its spacetime correlators, without a canonical description on a Cauchy surface. For the conformal GFFs studied here, previous results for the MI were obtained through the holographic description, in which the GFF corresponds to a free field in AdS \cite{RehrenAlgebraicHolography,DuetschRehren,BenedettiCasiniMartinez,Aharony:1999ti}. We compare with these results whenever possible; we are not aware of independent computations in the boundary QFT.

Besides \eqref{eq:tube-MI}, the MI of two diamonds obeys general results that do not require a local stress tensor. At long distance it is fixed by the lowest-dimension operator of the theory \cite{CardyMI,AgonFaulkner,CasiniTesteTorroba-MI}, and near contact it reflects the UV structure of the theory, which for the holographic GFF was obtained in \cite{BenedettiCasiniMartinez}. We discuss them for each example in Secs.~\ref{sec:scalar} and~\ref{sec:fermion}.

\subsection{Finite-basis implementation}
\label{sec:regulator}

The continuum problem \eqref{EV-Sorkin-Problem} can rarely be solved directly, and we approximate it by restricting the smearing functions to a finite-dimensional space, as in \cite{AHM2026}. Let $\{f_\alpha\}$ be a basis of smearing functions on a bounded region $\cR$ labelled by a discrete index $\alpha$. The kernels are represented by the matrices
\begin{equation}
\begin{aligned}\label{Kernel-Matrix-Elements}
W^{\cR}_{\beta\alpha}&=\int_\cR dV_X\int_\cR dV_Y\, f_\beta^*(X)W(X,Y)f_\alpha(Y),\\\;\\
i\Delta^{\cR}_{\beta\alpha}&=\int_\cR dV_X\int_\cR dV_Y\, f_\beta^*(X)\,i\Delta(X,Y)f_\alpha(Y)\,.
\end{aligned}
\end{equation}
Keeping the basis elements up to a cutoff $\alpha_{\max}$, \eqref{EV-Sorkin-Problem} becomes the finite generalized eigenvalue problem
\begin{equation}
\sum_{\alpha\leq\alpha_{\max}}\big(W^{\cR}_{\beta\alpha}-\lambda\, i\Delta^{\cR}_{\beta\alpha}\big)v_\alpha=0,\qquad \beta\leq\alpha_{\max},
\label{Discrete-Sorkin-Problem}
\end{equation}
whose eigenvalues define the truncated entropy $S_{\alpha_{\max}}(\cR)$ through \eqref{Entropy-Sorkin}. For two spacelike separated regions their algebras commute, so we use the direct sum of the bases of each region. The commutator matrix of the union is then block diagonal by microcausality, and the correlations between the regions enter only through the off-diagonal blocks of $W$. The truncated MI is
\begin{equation}
 I_{\alpha_{\max}}({\cal A}\!:\!{\cal B})=S_{\alpha_{\max}}({\cal A})+S_{\alpha_{\max}}({\cal B})-S_{\alpha_{\max}}({\cal A}\cup {\cal B}),
 \label{eq:MI-discrete}
\end{equation}
with the same truncation in the three terms, so that their UV contributions cancel. As the cutoff is removed, the truncated entropies grow without bound, reflecting the UV divergence of $S(\cR)$, while the truncated MI converges to the continuum one,
\begin{equation}
 I({\cal A}\!:\!{\cal B})=\lim_{\alpha_{\max}\to\infty} I_{\alpha_{\max}}({\cal A}\!:\!{\cal B}).
 \label{eq:discete-MI-limit}
\end{equation}
At finite cutoff, the retained smearings generate subalgebras of the continuum algebras of each region. Since the MI is monotonic under inclusions, $I_{\alpha_{\max}}$ is a lower bound of the continuum MI at every cutoff. 

We now specify the basis. In null coordinates the conformal kernels studied here factorize into a function of $\Delta u$ times a function of $\Delta v$. We therefore use products of Legendre polynomials in the two null coordinates, whose moments against each factor are Beta functions, which gives the diamond matrices in closed form. Each region in \eqref{eq:regions} is the image of the unit square $0<a,b<1$ under the affine map $t=h(a+b-1)$, $x=x_0+w(a-b)$, with $(h,w)=(\sqrt2\, l,\sqrt2\, l)$, $(\sqrt2\, l,\sqrt2\rho\, l)$ and $(\sqrt2\rho\, l,\sqrt2\, l)$ for $\cD$, $\cT$ and $\cS$, respectively. On every region we use the same construction,
\begin{equation}
 \Phi^{\cR}_{mn}=\frac{\ell_m(a)\,\ell_n(b)}{\sqrt{2hw}},\qquad
 \ell_n(a)=\sqrt{2n+1}\,P_n(2a-1),\qquad 0\leq m,n\leq\nmax ,
 \label{eq:basis}
\end{equation}
which is orthonormal on $\cR$ and contains $(\nmax+1)^2$ functions per field component. For the diamond $2a-1=v/l$ and $2b-1=u/l$, so that \eqref{eq:basis} is $P_m(v/l)P_n(u/l)$ up to normalization. 

For the fermion, the anticommutator is strictly positive on any finite family of smearings, and the problem is solved on the full $\Phi^{\cR}_{mn}$ space. For the scalar, the truncated commutator has null directions. As in \cite{AHM2026}, we remove them with a singular value decomposition, keeping the singular vectors above a relative threshold of $10^{-11}$. The number of null directions depends on the chosen basis and is not a property of the
continuum, and removing them is part of the definition of the regulator.

We now discuss the relation between $\nmax$ and a configuration-space cutoff. For theories with a local stress tensor, e.g.\ a massive scalar, a plane-wave basis on a region of size $l$ has frequencies $\omega_n\sim n/l$, and the truncation corresponds to a lattice spacing $\epsilon\sim l/\nmax$ \cite{SaravaniSorkinYazdi,AHM2026}. A GFF has a global Hamiltonian \cite{GreenbergGFF}, but no local energy density with which to assign an energy to modes localized in a region, and no truncation is canonically preferred. We use the polynomial degree as the resolution: $P_n$ has $n$ zeros, so higher degrees resolve shorter scales. Unlike plane waves, however, Legendre polynomials resolve the region non-uniformly, since their zeros are separated by $\sim l/n$ in the interior and by $\sim l/n^2$ near the endpoints, so $\nmax$ cannot be traded for a single lattice spacing. Any truncation $m\leq M$, $n\leq N$ keeps the product structure of \eqref{eq:basis}, which makes the diamond matrices factorize into two null factors. We take $M=N=\nmax$ because the square truncation is, in addition, invariant under the reflections $t\to-t$ and $x\to-x$ of each region. These exchange the two null directions and act on the basis as $\Phi_{mn}\to(-1)^{m+n}\Phi_{nm}$ and $\Phi_{mn}\to\Phi_{nm}$, and we use them in Secs.~\ref{sec:scalar} and~\ref{sec:fermion}. With this truncation we recover the continuum results that we can test, namely the universal long-distance coefficients and the timelike tube equality.

UV-divergent quantities depend on the details of the truncation, and for GFFs no truncation is preferred. For instance, $\cD$ and $\cT$ generate the same algebra in the continuum, but their truncated EE will grow at different rates with $\nmax$, see e.g.\ Figs.~\ref{fig:scalar}c and~\ref{fig:fermion}c below. We therefore extract physics mainly from the MI, and use the EE only to qualitatively characterize how the information content grows  with $\nmax$ for our basis, in line with \cite{AHM2026}. 

\section{The conformal scalar GFF}
\label{sec:scalar}

In this section we study the real conformal scalar GFF. Its spectral density in \eqref{eq:WD} is,
\begin{equation}\label{Scalar-GFF-def}
    \varrho(s)\propto  s^{\Delta-1} \quad \Rightarrow \quad
    W_\Delta(X,X')=\frac1{\big((x-x')^2-(t-t'- i 0^+)^2\big)^{\Delta}},
\end{equation}
where $X=(t,x)$ and the normalization of $\varrho$ is fixed by that of $W_\Delta$. This field is the boundary value of a free scalar of mass $m$ in AdS$_3$ with $m^2 L_{\rm AdS}^2=\Delta(\Delta-2)$ \cite{DuetschRehren,Aharony:1999ti}, where $L_{\rm AdS}$ is the AdS radius, which we use below to interpret the results. We focus on $\Delta=1/2$, for which the bulk field is conformally coupled, and use $\Delta=1/4$ and $\Delta=3/4$ to examine the dependence on the scaling dimension. We restrict to $0<\Delta<1$ for a simple reason. In null coordinates $W_\Delta$ is proportional to $(\Delta u-i0)^{-\Delta}(\Delta v-i0)^{-\Delta}$, and each factor is then locally integrable, so the matrix elements are ordinary integrals. For $\Delta\geq1$ they must be defined as distributions, as for the chiral current in \cite{AHM2026}. For integer $\Delta$ the commutator is supported on the light cone \cite{BolliniGiambiagi}, a special case that we do not study here.

We now present our results for $\ID$, $\IT$ and $\IS$ at $\rho=1/2$. For each region we build the matrices in the basis \eqref{eq:basis} and project out the null directions of the truncated commutator. For the three regions there are $(\nmax+1)$ of them at every $\nmax$. 

\begin{figure}[t]
\centering
\includegraphics[width=0.9\textwidth]{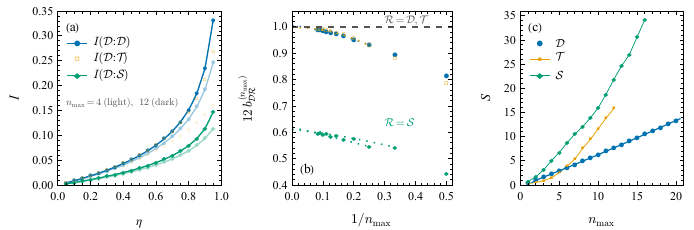}
\caption{Conformal scalar GFF, $\Delta=1/2$, $\rho=1/2$.
(a)~$\ID$, $\IT$ and $\IS$ against $\eta$ for $\nmax=4$ (light) and $\nmax=12$ (dark). The timelike lens lies on top of the diamond except close to contact. The spacelike lens stays below, and the gap does not close as $\nmax$ grows.
(b)~Long-distance coefficients $12\,b^{(\nmax)}_{\cD\cR}$ against $1/\nmax$, with extrapolations (dotted). For $\cR=\cD,\cT$ they approach one, the value fixed by \eqref{eq:scalar-long}; for $\cR=\cS$ they approach $0.61$.
(c)~Single-region entropies against $\nmax$. The line is the fit $A\nmax+B\ln\nmax+C+D/\nmax$ to $S(\cD)$.}
\label{fig:scalar}
\end{figure}

Fig.~\ref{fig:scalar} summarizes our results. $\IT$ approaches $\ID$ over the whole range of $\eta$, while $\IS$ stays below it, even at long distance. Near contact the MI diverges and the truncation becomes increasingly important, so the comparison is cleanest at long distance.

For two distant diamonds, the leading term of the MI of a CFT is fixed by its lowest-dimension operator \cite{CardyMI,AgonFaulkner,CasiniTesteTorroba-MI}. For a scalar of dimension $\Delta$,
\begin{equation}
 \ID=b_\Delta\,\eta^{2\Delta}+\dots,\qquad
 b_\Delta=\frac{\sqrt\pi\,\Gamma(2\Delta+1)}{4^{2\Delta+1}\Gamma(2\Delta+3/2)},\qquad b_{1/2}=\frac1{12},\qquad \eta\to0^+,
 \label{eq:scalar-long}
\end{equation}
which gives a normalization-independent check of the spacetime calculation. At finite resolution we define $b^{(\nmax)}_{\cD\cR}=\lim_{\eta\to0}I_{\nmax}(\cD\!\!:\!\!\cR)/\eta^{2\Delta}$, i.e.\ for $\Delta=1/2$ the slope of the curves of Fig.~\ref{fig:scalar}a at $\eta=0$. For two diamonds it increases from $12\,b^{(2)}_{\cD\cD}=0.816$ to $12\,b^{(12)}_{\cD\cD}=0.989$, and a fit $c_0+c_1/\nmax+c_2/\nmax^2$ extrapolates to $1.006$. The continuum value $b_{1/2}=1/12$ is thus reproduced at the percent level. The approach from below is expected, since the finite-resolution MI is a lower bound of the continuum one (Sec.~\ref{sec:regulator}); the small overshoot of the extrapolation reflects its precision.

$\IT$ approaches $\ID$ as the resolution increases. The ratio $\IT/\ID$ at $\eta=0.6$ is $0.92$, $0.96$, $0.985$ and $0.993$ for $\nmax=4$, $6$, $8$ and $12$. At $\nmax=12$ the two curves differ by less than $1\%$ for $\eta\leq0.6$, and by $6\%$ and $20\%$ at $\eta=0.85$ and $0.95$. Near contact the lens needs shorter-distance modes to rebuild the diamond, and the convergence is slower. The long-distance coefficient behaves in the same way: $12\,b^{(12)}_{\cD\cT}=0.991$, with extrapolated value $0.996$. At finite resolution it slightly exceeds that of the diamond, by $0.25\%$ at $\nmax=12$. This is allowed, since both are lower bounds of the same continuum value, but there is no reason to expect that the truncated diamond algebra always converges faster than others. A similar effect was observed for the chiral fermion in \cite{AHM2026}. 

$\IS$ remains below $\ID$, and the deficit does not close as the resolution increases. At $\nmax=12$ the ratio $\IS/\ID$ decreases from $0.60$ at large separation to $0.44$ at $\eta=0.95$. At $\eta=1/2$ it stays at $0.57\pm0.01$ for $4\leq\nmax\leq12$, oscillating between even and odd $\nmax$ with no drift, while over the same range $\IT/\ID$ moves from $0.92$ to $0.99$ at $\eta=0.6$. At long distance, $12\,b^{(\nmax)}_{\cD\cS}\simeq0.60$ at $\nmax=11,12$, and fits of the even and odd sequences extrapolate to $0.619$ and $0.611$. We therefore find
\begin{equation}
 \IS\simeq 0.61\,b_{1/2}\,\eta+\dots,\qquad \Delta=\frac12,\quad\rho=\frac12.
 \label{eq:scalar-qh}
\end{equation}
The deficit persists at long distance, far from contact, where the truncation is under control. By the argument of Sec.~\ref{sec:geometry}, it shows that $\cA(\cS)\subsetneq\cA(\cD)$: the algebra of the diamond is not generated near its Cauchy surface. The long-distance law keeps the power $\eta^{2\Delta}$, which is fixed by the lowest-dimension operator, but not its coefficient. The coefficient $b_\Delta$ in \eqref{eq:scalar-long} is universal for diamonds, whose algebras are related by conformal transformations and have a geometric modular flow \cite{CasiniTesteTorroba-MI,AgonCasiniGursoyPlanas}. The algebra of $\cS$ is strictly smaller and is not of this type, so its coefficient is not fixed by conformal symmetry, and monotonicity only requires it to be smaller.

In the short distance limit, the conformal scalar GFF differs sharply from a local two-dimensional QFT. For the conformal scalar, a holographic bulk calculation predicts \cite{BenedettiCasiniMartinez} 
\begin{equation}
 I(\cD\!:\!\cD)=\frac{\pi k_3}{2}\frac 1{\sqrt{1-\eta}}
 +c_{\Delta}\ln\frac1{1-\eta}+\dots
 \qquad c_{\Delta}=\frac{1-\Delta}{6}
 \label{eq:contact}
\end{equation}
Here $k_3\simeq0.03965$ is the coefficient of the MI per unit length
between nearby parallel boundaries for a real scalar in three spacetime
dimensions \cite{CasiniHuertaReview}. In the AdS computation, one can see that the power divergence comes from the bulk field, while the logarithm is a boundary contribution \cite{BerthiereSolodukhin,FursaevSolodukhin}. 
The leading singularity is much stronger than the logarithm of a local two-dimensional CFT. Following \cite{BenedettiCasiniMartinez} we call it a volume term. Two diamonds near contact are conformally related to an interval of half-length $r_c$ and the complement of a slightly larger interval, at a distance $\epsilon_c$, with $1-\eta=\epsilon_c^2/(4r_c^2)$. In that configuration the leading term reads $\pi k_3\,r_c/\epsilon_c$: it grows with the size of the region in units of the cutoff, rather than with its boundary, which in $1+1$ dimensions would only give a logarithm. In the bulk it is the area term of the free AdS field. For $\Delta=1/2$ the bulk field is conformal to a massless field in flat half-space, and $\pi k_3\,r_c/\epsilon_c$ is the MI of two parallel curves of length $\pi r_c$, the semicircle that separates the two regions in the bulk, at a distance $\epsilon_c$. From the boundary point of view, the volume term shows that the degrees of freedom
entangled across the gap grow in number with the length of the region, and not only with
its number of endpoints. It is a property of the diamond algebras and should not be
confused with the failure of the time-slice property, which is what the comparison between
$\cS$ and $\cD$ tests. For the Dirac GFF the two effects behave differently as $\nu\to0$ (Sec.~\ref{sec:fermion}). 

At finite $n_{\rm max}$, the MI cannot resolve an arbitrarily small gap and
saturates near $\eta=1$. The continuum contact law must therefore be
tested after increasing the resolution at fixed separation. A useful
quantity that we use for fitting is
\begin{equation}
 F(\eta)\equiv\frac{\dd I(\cD\!:\!\cD)}{\dd\ln[1/(1-\eta)]}
 \simeq\frac\alpha2\frac1{\sqrt{1-\eta}}+\beta\;, \qquad \eta\to1^-,
 \label{eq:contact-F}
\end{equation}
where $\alpha=\pi k_3/2$ and $\beta=c_\Delta$ are the coefficients of the two singular terms in \eqref{eq:contact}. This removes the finite constant in the MI and converts the leading
singularity into a straight line when plotted against
$\frac{1}{\sqrt{1-\eta}}$. We extrapolate the discretized $F_{n_{\rm max}}$ at each separation and restrict
the comparison to the range where the extrapolations remain stable. 

\begin{figure}[t]
\centering
\includegraphics[width=0.8\textwidth]{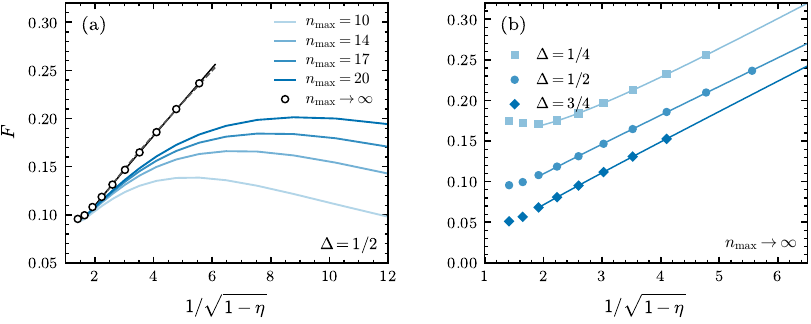}
\caption{Conformal scalar GFF near contact.
(a)~$F$ against $(1-\eta)^{-1/2}$ for $\Delta=1/2$ and $\nmax=10,14,17,20$ (light to dark). Open circles show the extrapolation $\nmax\to\infty$ in the controlled range. The solid line is a fit $\frac\alpha2 u+\beta+\gamma/u$, with $u=(1-\eta)^{-1/2}$; the dashed line fixes $\alpha=\pi k_3/2$.
(b)~Extrapolated $F$ for $\Delta=1/4$, $1/2$ and $3/4$. The slopes are similar, while the intercepts depend on $\Delta$.}
\label{fig:contact}
\end{figure}

Fig.~\ref{fig:contact} shows the expected linear growth. Fits including only the first inverse-power correction give $\alpha$ between $0.06$ and $0.08$ for $\Delta=1/4$, $1/2$ and $3/4$, compared with $\pi k_3/2\simeq0.0623$. This supports a common leading coefficient of the predicted size. The value shifts when further subleading terms are included, so the data should not be read as a precision measurement of $k_3$. The logarithmic coefficient is harder to isolate. For $\Delta=1/2$, fits with $\alpha$ free give $\beta$ between $0.04$ and $0.2$. Fixing $\alpha=\pi k_3/2$ narrows this to $0.055$--$0.075$, compared with $c_{1/2}=1/12\simeq0.083$, and gives $0.10$--$0.11$ and $0.02$--$0.04$ for $\Delta=1/4$ and $3/4$, compared with $0.125$ and $0.042$. The sign, the size and the decrease with $\Delta$ agree with \eqref{eq:contact}. Separating $\beta$ from $\alpha$ would require the range $1-\eta\lesssim10^{-2}$, which is not controlled at the available resolutions. The same ultraviolet structure is visible in the entropies (Fig.~\ref{fig:scalar}c). The entropy of the diamond grows linearly with the resolution: the form $A\nmax+B\ln\nmax+C+D/\nmax$ describes it for $\nmax\geq6$, with $A=0.76$ stable to $1\%$ under changes of the fitting window, while $B$ is not determined. A linear growth is what the volume term leads one to expect if $\nmax$ plays the role of $l/\epsilon$, but the polynomial resolution is not uniform (Sec.~\ref{sec:regulator}), and we do not attach a physical meaning to $A$. The entropies of $\cT$ and $\cS$ follow no simple law over the available range.

\begin{figure}[t!]
     \centering
     \begin{subfigure}[b]{0.49\textwidth}
         \centering
         \includegraphics[width=\textwidth]{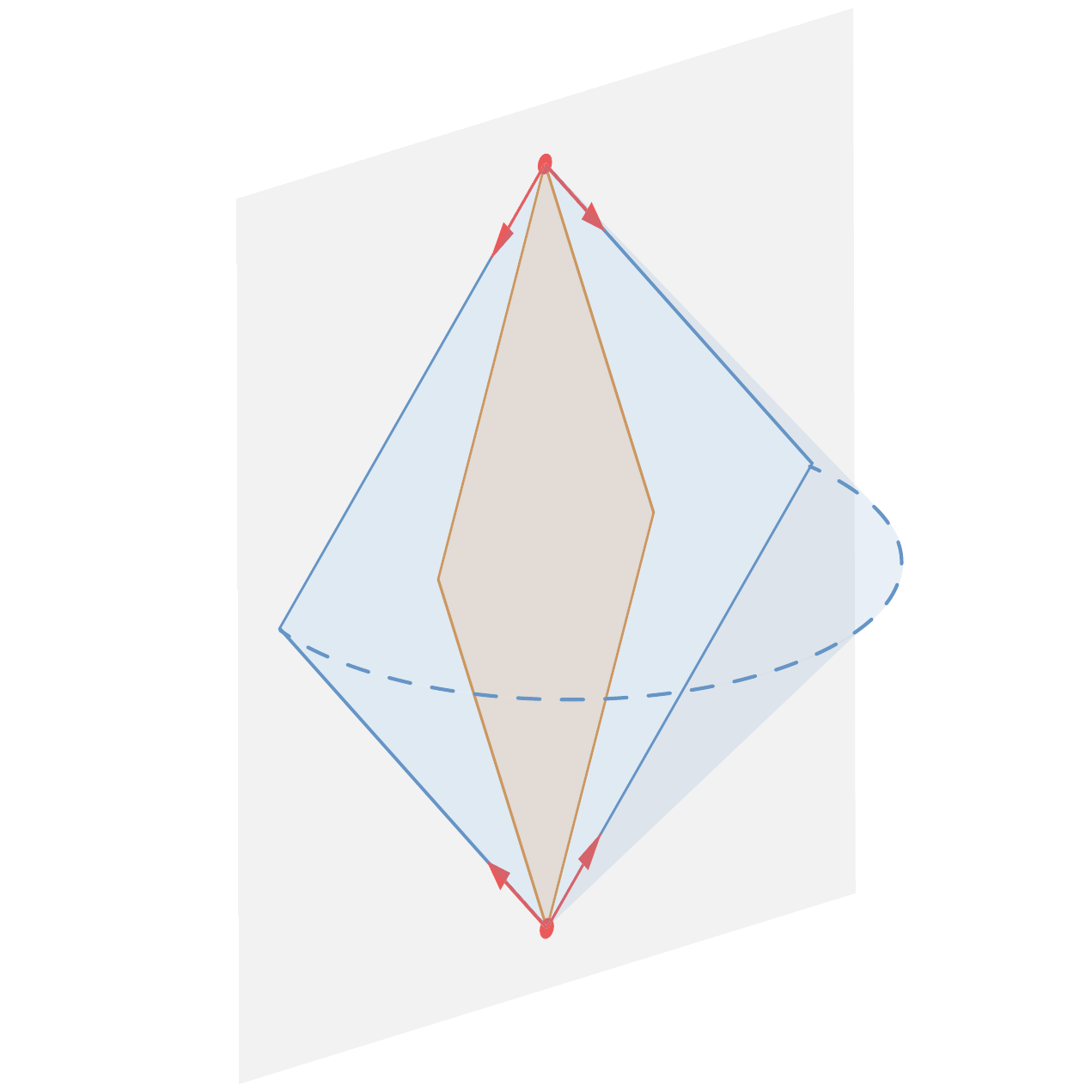}
     \end{subfigure}
     \begin{subfigure}[b]{0.49\textwidth}
         \centering
         \includegraphics[width=\textwidth]{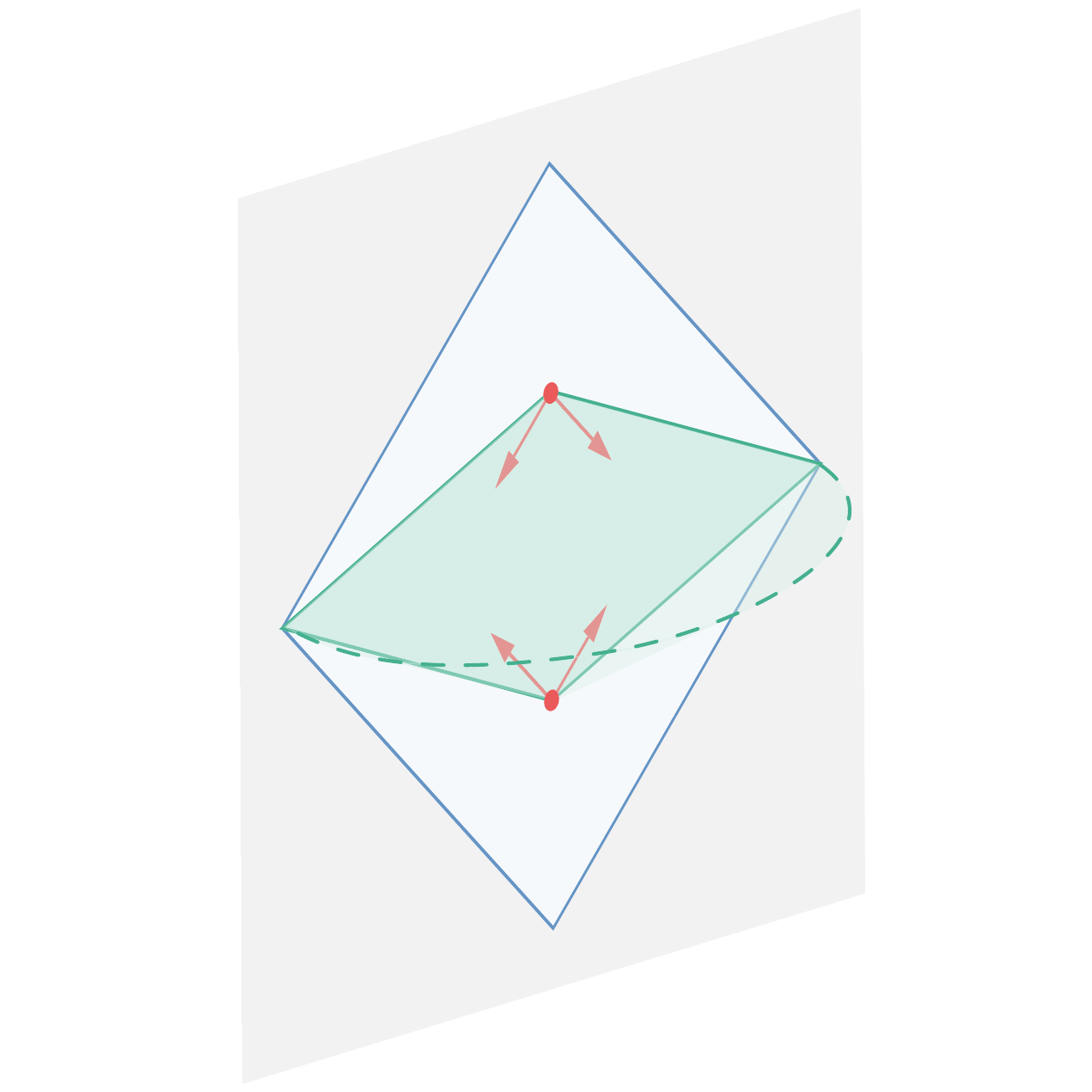}
    \end{subfigure}
        \caption{Bulk picture of the lenses. Left: the timelike lens $\cT$ inside $\cD$. The causal wedges of the thin diamonds along the segment joining the tips of $\cD$ have the whole causal wedge $\cW(\cD)$, bounded by the dashed semicircle, as their bulk causal completion. Right: the spacelike lens $\cS$. The wedges of the diamonds it contains do not reach the deepest part of $\cW(\cD)$, so $\cW(\cS)\subsetneq\cW(\cD)$.}
        \label{fig:bulk}  
\end{figure}

We close this section with a bulk picture of \eqref{eq:tube-alg} for this holographic example \cite{RehrenAlgebraicHolography,DuetschRehren,HKLL}. The additive algebra of a boundary diamond $\cD$ coincides with the algebra of the free bulk field in its causal wedge $\cW(\cD)$, the set of bulk points that can both receive signals from $\cD$ and send signals to it. By additivity, the algebra of a general boundary region $\cR$ is generated by those of the diamonds it contains. In the bulk, it is the algebra of the causal completion of the union of their causal wedges, which we denote $\cW(\cR)$. Fig.~\ref{fig:bulk} illustrates $\cW(\cT)$ and $\cW(\cS)$. For $\cT$, the wedges of the thin diamonds along the segment joining the tips of $\cD$ have $\cW(\cD)$ as their bulk causal completion, so $\cW(\cT)=\cW(\cD)$: this is the bulk image of the timelike tube theorem. For $\cS$, the diamonds it contains are at most as tall as $\cS$, and their wedges reach a depth of at most $\sqrt2\rho\,l$ above the center of $\cD$, while $\cW(\cD)$ reaches $\sqrt2\,l$. Hence $\cW(\cS)\subsetneq\cW(\cD)$, and a bulk region inside $\cW(\cD)$ is spacelike to all of $\cS$. Since these bulk inclusions translate into inclusions of algebras, $\cA(\cS)\subsetneq\cA(\cD)$ for every $\rho<1$. Monotonicity then gives $\IS\leq\ID$, and the strict inequality is what we find in Fig.~\ref{fig:scalar}.

\section{The conformal Dirac GFF}
\label{sec:fermion}

In this section we study a second GFF with a holographic dual, a complex two-component conformal Dirac field of dimension $\Delta_\psi=\frac12+\nu$. It is the Gaussian theory underlying the long-range fermion models of \cite{Chai}. In the spectral representation of the Dirac field, $W(X,Y)=\int_0^\infty\dd s\,\varrho(s)\,i\partial\!\!\!/_X W_{\sqrt s}(X,Y)\,\gamma^0$, the spectral density is the same as that of the scalar of dimension $\nu$, $\varrho(s)\propto s^{\nu-1}$. In a chiral basis the chiralities decouple and we get,
\begin{equation}\label{Fermion-GFF-def}
 W_+(X,Y)=\frac{e^{-i\pi(1+2\nu)/2}}{(\Delta u-i0)^{1+\nu}\,(\Delta v-i0)^{\nu}},\qquad
 Q_+(X,Y)=W_+(X,Y)+W_+(Y,X),
\end{equation}
with $\Delta u=u_X-u_Y$, $\Delta v=v_X-v_Y$, while $W_-$ and $Q_-$ follow by exchanging $u$ and $v$. The phase makes $W_+$ positive, $Q_+$ vanishes at spacelike separation, and the overall normalization drops out of the Sorkin problem. Each component is a product of two chiral factors of weights $(1+\nu)/2$ and $\nu/2$, i.e.\ spin $1/2$ and dimension $\Delta_\psi$. At $\nu=0$, $W_+$ depends only on $u$: this is the unitarity bound for a spinor, where the GFF becomes the free massless Dirac field and the time-slice property holds. The parameter $\nu$ thus measures the distance to a local theory. Each chiral component is dual to a free spinor of mass $m$ in AdS$_3$ with $|m L_{\rm AdS}|=|\nu-\frac12|$ \cite{HenningsonSfetsos} (in the alternative quantization for $\nu<\frac12$), so the Dirac GFF corresponds to two bulk spinors, which are massless for $\nu=\frac12$. For reasons similar to the scalar, we restrict to $0<\nu<1$. Then $(\Delta v-i0)^{-\nu}$ is locally integrable, and $(\Delta u-i0)^{-1-\nu}=-\nu^{-1}\partial_u(\Delta u-i0)^{-\nu}$, so the matrix elements follow from integrable kernels after one integration by parts.

For fermions the Sorkin problem is posed with $Q$, see Sec.~\ref{sec:sorkin}. For $0<\nu<1$, $Q$ is strictly positive on any finite family of smearings, and no direction is projected out. The $W_\pm$ components decouple and yield identical contributions to entropy and MI at each $\nmax$, hence $S=2S^{(+)}$ and $I=2I^{(+)}$. Furthermore,
on the diamond $W_+$ factorizes into chiral matrices, $W_\cD\propto K_{1+\nu}\otimes K_\nu$, and the modular energies of the two factors add. This reduces $S(\cD)$ to two $(\nmax+1)$-dimensional problems, which we solve in high precision up to $\nmax=60$. For the lenses we use the full matrices, whose condition number, the ratio between the
largest and the smallest eigenvalue of $Q$, grows exponentially with $\nmax$; in double-precision arithmetic, with about 16 significant digits, this limits $S(\cT)$ to
$\nmax\leq12$.

\begin{figure}[t]
\centering
\includegraphics{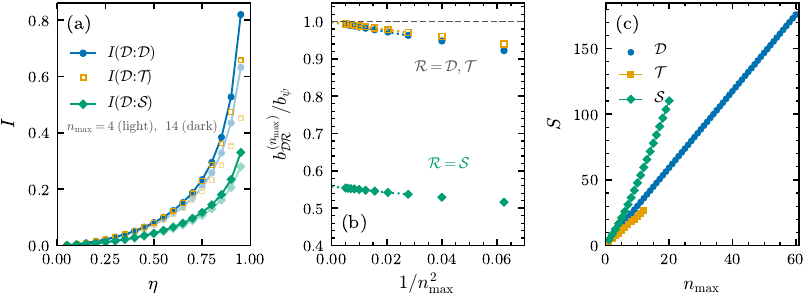}
\caption{Conformal Dirac GFF, $\nu=1/4$, $\rho=1/2$, both components.
(a)~$\ID$, $\IT$ and $\IS$ against $\eta$ for $\nmax=4$ (light) and $\nmax=14$ (dark).
(b)~Long-distance coefficients $b^{(\nmax)}_{\cD\cR}/b_\psi$ against $1/\nmax^2$, with extrapolations $c_0+c_1/\nmax^2+c_2/\nmax^4$ (dotted). The dashed line is the continuum value \eqref{eq:fermion-long}.
(c)~Single-region entropies against $\nmax$. $S(\cD)$ is computed up to $\nmax=60$ from the chiral factorization, $S(\cT)$ up to $\nmax=12$ and $S(\cS)$ up to $\nmax=20$. The line is the fit \eqref{eq:fermion-entropy} for $\nmax\geq8$.}
\label{fig:fermion}
\end{figure}

With the correlators \eqref{Fermion-GFF-def} at hand, we follow the arguments in Sec. \ref{sec:setup} to obtain the relevent mutual information computations for this theory. Fig.~\ref{fig:fermion}a shows the three MIs for $\nu=1/4$ and $\rho=1/2$. The broad picture is the same as for the scalar. $\IT$ lies on top of $\ID$ except near contact. At $\nmax=14$ the ratio $\IT/\ID$ is $1.001$ and $0.998$ at $\eta=0.1$ and $0.5$, and $0.90$ and $0.80$ at $\eta=0.9$ and $0.95$, where it still grows with the resolution: at $\eta=0.9$ it goes from $0.81$ at $\nmax=4$ to $0.90$ at $\nmax=14$. $\IS$ stays well below, with $\IS/\ID=0.557$, $0.539$, $0.445$ and $0.403$ at the same values of $\eta$ for $\nmax=14$. Between $\nmax=4$ and $14$ this ratio changes by less than $5\times10^{-3}$ for $\eta\leq0.5$, and at $\eta=0.9$ it decreases from $0.473$ to $0.445$. The deficit does not close as the resolution increases, and near contact it even grows slightly.

For two distant diamonds the leading term is again fixed by the lowest-dimension operator, now the spinor field itself,
\begin{equation}
 \ID=b_\psi(\nu)\,\eta^{1+2\nu}+\dots,\qquad
 b_\psi(\nu)=4\,b_{\frac12+\nu}=\frac{\sqrt\pi\,\Gamma(2\nu+2)}{4^{2\nu+1}\,\Gamma(2\nu+5/2)},\qquad\eta\to0^+.
 \label{eq:fermion-long}
\end{equation}

Each complex component contributes twice the coefficient \eqref{eq:scalar-long} of a real scalar of the same dimension, and the spin does not enter. It reduces to the exact value at $\nu=0$, and the results below reproduce it to $10^{-3}$ for $\nu=1/4$ and $1/2$. At $\nu=0$, $b_\psi=1/3$ is the coefficient of the exact result $\ID=-\frac13\ln(1-\eta)$ of the free massless Dirac field \cite{CasiniHuertaReview,AHM2026}; for $\nu=1/4$ and $1/2$ it gives $3\pi/64$ and $1/15$. We define $b^{(\nmax)}_{\cD\cR}$ as in Sec.~\ref{sec:scalar}, with $\Delta\to\Delta_\psi$. At $\nu=1/4$, $b^{(\nmax)}_{\cD\cD}/b_\psi=0.9225$, $0.9857$ and $0.9924$ for $\nmax=4$, $10$ and $14$. The deficit decreases as $1/\nmax^2$ (Fig.~\ref{fig:fermion}b), and a fit $c_0+c_1/\nmax^2+c_2/\nmax^4$ extrapolates to $0.9994$; at $\nu=1/2$ the same procedure gives $0.9990$. The approach is monotonic, as expected for fermions: no direction is projected out, so the
smearings retained at $\nmax$ are also retained at $\nmax+1$, the truncated algebras grow
with $\nmax$, and by monotonicity so does the truncated MI.
The timelike lens converges to the same value: $b^{(\nmax)}_{\cD\cT}/b^{(\nmax)}_{\cD\cD}-1=0.019$, $0.0047$, $0.0021$ and $0.0016$ for $\nmax=4$, $8$, $12$ and $14$, and the extrapolated ratio is $1.0001$. As for the scalar, a ratio above one is allowed at finite resolution, since both coefficients are lower bounds of the same continuum value.

\begin{figure}[t]
\centering
\includegraphics{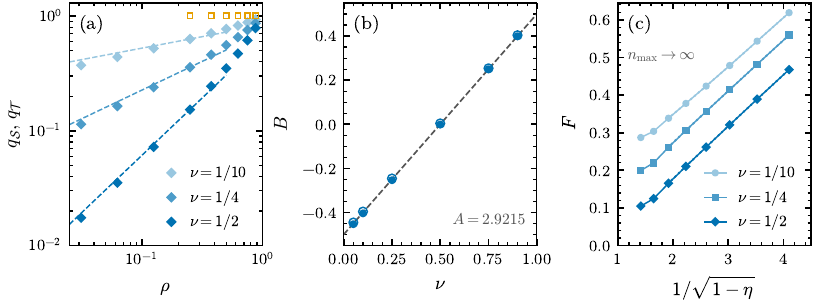}
\caption{Dependence of the Dirac GFF on the shape of the lens and on the dimension.
(a)~Long-distance ratio $q_\cS$ at $\nmax=10$ against $\rho$, for $\nu=1/10$, $1/4$ and $1/2$, with guides $\propto\rho^{2\nu}$ through $\rho=1/4$. Open squares: $q_\cT$ at $\nu=1/4$, for $\rho\geq1/4$; thinner timelike lenses are too ill-conditioned for double precision at this resolution.
(b)~Logarithmic coefficient $B$ of $S(\cD)$ in \eqref{eq:fermion-entropy} against $\nu$, from the last fitting window (open) and its extrapolation (filled). The dashed line is $B=\nu-1/2$, for the Legendre basis \eqref{eq:basis}. The linear coefficient is $A=2.9215$ for every $\nu$.
(c)~$F$ of \eqref{eq:contact-F}, extrapolated to $\nmax\to\infty$, against $(1-\eta)^{-1/2}$ for $\nu=1/10$, $1/4$ and $1/2$, in the range where the extrapolation is controlled. The lines are fits $\frac\alpha2u+\beta+\gamma/u$.} 
\label{fig:fermion-limits}
\end{figure}

The spacelike lens keeps the power $\eta^{1+2\nu}$ but not the coefficient. We measure this with the long-distance ratios
\begin{equation}
q^{(\nmax)}_\cR=\frac{b^{(\nmax)}_{\cD\cR}}{b^{(\nmax)}_{\cD\cD}},\qquad \cR=\cT,\cS,
 \label{eq:qR}
\end{equation}
and write $q_\cR$ for their limit $\nmax\to\infty$. At $\rho=1/2$, $q^{(\nmax)}_\cS$ is $0.5599$, $0.5579$, $0.5583$ and $0.5584$ for $\nmax=4$, $8$, $12$ and $14$, and its extrapolation is $0.5588$. We therefore find
\begin{equation}
 \IS\simeq0.559\,b_\psi(\nu)\,\eta^{1+2\nu}+\dots,\qquad\nu=\frac14,\quad\rho=\frac12,
 \label{eq:fermion-qh}
\end{equation}
with an uncertainty of $10^{-3}$ in the coefficient from the residual drift. The long-distance deficit is $44\%$, close to the $39\%$ of the scalar, and it has the same meaning. It shows that $\cA(\cS)\neq\cA(\cD)$ also for the fermion, and its coefficient is not fixed by conformal symmetry because $\cA(\cS)$ is not the algebra of a diamond.

The size of the deficit depends on the shape of the lens. Fig.~\ref{fig:fermion-limits}a shows the long-distance ratios $q_\cT$ and $q_\cS$ against $\rho$ at $\nmax=10$.  The timelike ratio stays at one, $q_\cT-1\simeq0.003$ for $1/4\leq\rho\leq7/8$, as the timelike tube theorem requires for every $\rho$. The spacelike ratio tends to one as $\rho\to1$, where $\cS$ becomes $\cD$, and decreases as the lens becomes thinner: at $\nu=1/4$ it goes from $0.866$ at $\rho=7/8$ to $0.358$ at $\rho=1/4$ and $0.114$ at $\rho=1/32$. For thin lenses the data suggest
\begin{equation}
 q_\cS(\rho)\simeq C_\nu\,\rho^{2\nu}=C_\nu\,\rho^{2\Delta_\psi-1},\qquad\rho\to0 .
 \label{eq:qS-rho}
\end{equation}
The local exponents $\dd\ln q_\cS/\dd\ln\rho$ between $\rho=1/32$ and $1/16$ are $0.238$, $0.526$ and $1.015$ for $\nu=1/10$, $1/4$ and $1/2$, and they decrease toward $2\nu$ as $\rho$ decreases. 
Even without a first principle argument, a heuristic argument supports the consistency of \eqref{eq:qS-rho}. Consider the field averaged over a slab of temporal thickness $\tau$, proportional to $\rho$. Its correlation with a distant region does not depend on $\tau$, but its norm does. The spectral weight of $Q$ grows as $\omega^{2\nu-1}$ at high frequency, and the slab samples frequencies up to $1/\tau$, so the norm grows as $\tau^{-2\nu}$. The normalized coupling squared, and with it the long-distance MI, then scales as $\tau^{2\nu}$. In a thin slab, the high-frequency part of the spectral continuum inflates the fluctuations of the field without improving its correlation with distant regions. The exponent vanishes at the unitarity bound, where the field is free and the time-slice property holds, so that $\cA(\cS)=\cA(\cD)$ at $\nu=0$.

Near contact the fermion shows the same volume term as the scalar. The bulk argument below \eqref{eq:contact} applies to each of the two bulk spinors, and gives
\begin{equation}
 \ID=\pi k_3^{\rm D}\,\frac{1}{\sqrt{1-\eta}}+\beta_\psi\ln\frac1{1-\eta}+O(1),\qquad \pi k_3^{\rm D}\simeq0.227,
 \label{eq:fermion-contact}
\end{equation}
where $k_3^{\rm D}\simeq0.0722$ is the coefficient of the MI between nearby parallel surfaces for a free massless Dirac field in $2+1$ dimensions \cite{CasiniHuertaReview}. The leading coefficient is independent of $\nu$, since the bulk mass does not affect the area term, while we have no prediction for $\beta_\psi$. Fig.~\ref{fig:fermion-limits}c shows $F$, extrapolated to $\nmax\to\infty$ in the range $\eta\leq0.94$ where the extrapolation is controlled, for $\nu=1/10$, $1/4$ and $1/2$. The three curves are straight and parallel, and $F$ decreases as $\nu$ grows. Fits of the form $\frac\alpha2u+\beta+\gamma/u$ give $\alpha$ between $0.26$ and $0.275$ for the three values of $\nu$. Adding further corrections, or changing the extrapolation in $\nmax$, lowers it to $0.15$--$0.26$, and in every variant the three values of $\nu$ agree to within $10\%$. The data thus support a $\nu$-independent leading coefficient of the predicted size, $\alpha\simeq0.2$--$0.27$, but, as for the scalar, they are not a precision measurement of $k_3^{\rm D}$. The extrapolation in $\nmax$ is essential: at fixed $\nmax$ the MI saturates near contact, and the same fit applied to $\nmax=14$ or $20$ gives $\alpha\simeq0.07$ or $0.12$. The intercept is not determined, since $\beta$ varies between $-0.1$ and $0.45$ with the form of the fit.

The entropies show the same ultraviolet growth. The entropy of the diamond grows linearly with the resolution (Fig.~\ref{fig:fermion}c), from $2\ln2$ at $\nmax=0$ to $41.82$ at $\nmax=14$ and $175.90$ at $\nmax=60$. Among the forms we tried, the one that best predicts the points $41\leq\nmax\leq60$ from a fit on $8\leq\nmax\leq40$ is
\begin{equation}
 S(\cD)=A\,\nmax+B\ln\nmax+C+\frac{D_1}{\nmax}+\frac{D_2}{\nmax^2},
 \label{eq:fermion-entropy}
\end{equation}
with a maximal error of $2.5\times10^{-4}$. Fitting it on moving windows and extrapolating, we find $A=2.9215$ for six values $1/20\leq\nu\leq9/10$, with differences below $5\times10^{-5}$. The logarithmic coefficient depends on $\nu$ (Fig.~\ref{fig:fermion-limits}b), and agrees with
\begin{equation}
 B(\nu)=\nu-\tfrac12=\Delta_\psi-1
 \label{eq:fermion-B}
\end{equation}
to $5\times10^{-3}$. Both coefficients are properties of the truncation: we have checked that if the Legendre polynomials of each null factor are replaced by $(1-x^2)^{h-1/2}C^{(h)}_n(x)$, $x=2a-1$, with $h$ the weight of that chiral factor, the same fits give the same $A$ but $B=\tfrac12-\nu$. As for the scalar, we therefore do not attach a physical meaning to $A$ or $B$. 
As discussed in Sec.~\ref{sec:regulator}, truncated entropies of different regions cannot be compared at equal $\nmax$, which does not correspond to a common spatial resolution: $S(\cT)$
grows more slowly than $S(\cD)$, although $\cA(\cT)=\cA(\cD)$, while $S(\cS)=110.20$ exceeds
$S(\cD)=59.28$ at $\nmax=20$, although $\cA(\cS)\subsetneq\cA(\cD)$.

The limit $\nu\to0$ separates the ultraviolet data from the long-distance data. At $\nu=0$ the field is the free massless Dirac fermion, with $\ID=-\frac13\ln(1-\eta)$. In the diamond basis $Q$ then has $\nmax(\nmax+1)$ null directions per component, and after projecting them the method reproduces the exact result, with deficits of $0.6\%$, $0.8\%$ and $1.6\%$ at $\eta=0.3$, $0.6$ and $0.9$ for $\nmax=12$. The entropy grows only logarithmically, $S(\cD)=\ln(\nmax+1)+1.485$. The long-distance data are continuous at $\nu=0$: $b_\psi(\nu)\to1/3$, and the exponent in \eqref{eq:qS-rho} vanishes, but the ultraviolet data are not. The entropy changes from linear to logarithmic growth, with $S(\cD)=47.42$ at $\nu=1/20$ against $4.32$ at $\nu=0$ for $\nmax=16$. The near-contact coefficient changes from $\alpha=0$ to $\alpha\simeq0.2$--$0.27$, with no decrease down to $\nu=1/10$. An arbitrarily small departure from the unitarity bound removes the field equation $\partial_v\psi_+=0$, and with it the relations between smeared fields that reduce the number of independent modes per component from $(\nmax+1)^2$ to $\nmax+1$, while the correlations at long distance change continuously.

\section{Discussion and Conclusions}
\label{sec:discussion}

In this work, we have implemented a spacetime technique developed in Ref.~\cite{AHM2026}, based on the Sorkin prescription \cite{SorkinEntropy,SaravaniSorkinYazdi}, to study mutual information (MI) and entanglement entropy (EE) in generalized free fields (GFFs). Our method computes information-theoretic measures directly from the spacetime correlators of the theory, projected onto a finite basis of polynomials supported in each region, and is therefore applicable to any GFF without requiring a local field equation. Because GFFs with a continuous spectral density do not satisfy the time-slice axiom, standard canonical methods on a spatial slice are unavailable. Hence, GFFs parametrized by different spectral densities \(\varrho(s)\) provide a natural setting in which the spacetime formulation is the privileged framework against more standard approaches.

When the time slice axiom fails, algebras must be assigned directly to spacetime regions rather than to spatial slices. Even for causally complete regions, however, the assignment of an algebra in a GFF is generally not unique. In a holographic setting, this non uniqueness is reflected geometrically in the distinction between different bulk regions associated with the same boundary domain \cite{BenedettiCasiniMartinez}: whereas the entanglement-wedge algebra reproduces the standard holographic area law, the additive algebra generated purely by boundary fields smeared inside the spacetime region corresponds to the bulk causal wedge and exhibits a volume law scaling near contact.

From the boundary perspective followed here, computing entanglement measures via Gaussian formulas in terms of restricted spacetime correlation functions uniquely selects the additive algebra associated with the correlator, which in the holographic context corresponds to the causal wedge \cite{RehrenAlgebraicHolography,DuetschRehren}.

We focused here on two conformal examples in $(1+1)$ dimensions, a scalar and a Dirac GFF, both of which admit known holographic duals. For both models, the MI between a diamond and a timelike lens approaches the diamond-diamond result as the ultraviolet cutoff is increased, while the MI between a diamond and a spacelike lens retains a clear deficit. This distinction is our main physical result: the timelike tube theorem holds, whereas the time slice property fails. For the Dirac GFF, we find that the fraction of the
long-distance MI retained by thin spacelike lenses
is consistent with a power law of the form $\rho^{2\nu}$, which has a smooth free field $\nu\to0$ limit.
On the other hand, the short distance MI has a volume law for any $\nu>0$ and jumps suddenly to an area law at $\nu=0$.
Notably, while previous holographic calculations for conformal GFFs \cite{BenedettiCasiniMartinez} were restricted to boundary regions defined at fixed time, our framework tests these algebraic properties directly on the QFT side across genuinely spacetime regions, while successfully passing all consistency checks against existing holographic benchmarks. Furthermore, while holographic methods such as in \cite{BenedettiCasiniMartinez} predict leading coefficients of asymptotic expressions, we obtain a numerical prediction for the GFF MI in the full range of $\eta\in[0,1]$, with precision dropping near $\eta\to1^-$, where the finite resolution limits the extrapolation.

Looking ahead, our framework opens several natural directions for future work. A first immediate extension is the systematic study of gapped, non conformal GFFs, such as a massive scalar defined by a fractional wave operator, see e.g.\ \cite{BolliniGiambiagi,BarciOxmanRocca}. Preliminary checks in this model already indicate that the time slice axiom continues to fail while the timelike tube theorem holds, as expected from its continuous spectral measure. However, we leave a detailed analysis of its short and long distance asymptotics for future investigation. This model has the same short-distance behavior as the conformal scalar, and it is the boundary value of a massive free field in a half-space, whose bulk does not terminate; in our preliminary data its near-contact behavior does not depend on the mass. In Ref.~\cite{BenedettiCasiniMartinez} it was suggested that when the holographic bulk terminates at a finite radial distance, analogous to Kaluza-Klein compactifications, the volume law scaling might disappear in favor of an area law; this corresponds instead to a discrete spectral density. 
Exploring how different spectral densities $\varrho(s)$ govern the distribution of local degrees of freedom in spacetime and the possible transition between volume and area law behavior, alongside establishing universal eigenvalue threshold criteria in the finite-basis implementation, remains an important open problem.

Furthermore, because the Sorkin prescription is manifestly covariant, it can be naturally extended to Gaussian QFTs on curved spacetimes without requiring a spatial lattice in configuration space, provided one carefully characterizes the physical meaning of the momentum space cutoff in the ultraviolet. Finally, our formalism offers a concrete perspective on timelike entanglement: while the statistical interpretation of timelike entanglement entropy remains under debate in the literature, our spacetime construction guarantees real valued EE and MI for any spacetime region, allowing direct tests against holographic predictions for time and space slabs on compact manifolds, as well as explorations of genuinely non holographic GFFs, which are currently under study.

\section*{Acknowledgments}
RA and PJM are supported by CONICET (PIP grant PIP 11220250101210CO) and UNLP, Argentina. MH is supported by CONICET (PIP
grant 11220200101008CO), CNEA, Instituto Balseiro, UNCuyo, and a
Simons Foundation targeted grant to institutions.

\newpage

\bibliographystyle{ytphys} 
\bibliography{gff_spacetime_refs}

@article{Aharony:1999ti,
    author = "Aharony, Ofer and Gubser, Steven S. and Maldacena, Juan Martin and Ooguri, Hirosi and Oz, Yaron",
    title = "{Large N field theories, string theory and gravity}",
    eprint = "hep-th/9905111",
    archivePrefix = "arXiv",
    reportNumber = "CERN-TH-99-122, HUTP-99-A027, LBNL-43113, RU-99-18, UCB-PTH-99-16, LBL-43113",
    doi = "10.1016/S0370-1573(99)00083-6",
    journal = "Phys. Rept.",
    volume = "323",
    pages = "183--386",
    year = "2000"
}

@misc{AHM2026,
 author = {Arias, Ra{\'u}l E. and Huerta, Marina and Martinez, Pedro J.},
 title = {Mutual Information in spacetime},
 year = {2026}, eprint = {2609.12047},
 note = {\href{https://arxiv.org/abs/2609.12047}{arXiv:2609.12047}}, archivePrefix = {arXiv}, primaryClass = {hep-th}
}

@article{SorkinEntropy,
 author = {Sorkin, Rafael D.},
 title = {Expressing entropy globally in terms of {(4D)} field-correlations},
 journal = {J. Phys. Conf. Ser.}, volume = {484}, pages = {012004}, year = {2014},
 eprint = {1205.2953},
archivePrefix = {arXiv}, primaryClass = {hep-th}
}

@article{SaravaniSorkinYazdi,
 author = {Saravani, Mehdi and Sorkin, Rafael D. and Yazdi, Yasaman K.},
 title = {Spacetime Entanglement Entropy in {$1+1$} Dimensions},
 journal = {Class. Quant. Grav.}, volume = {31}, pages = {\,}, year = {2014},
 eprint = {1311.7146},
 archivePrefix = {arXiv}, primaryClass = {hep-th}
}

@misc{JonesYazdi,
 author = {Jones, Joshua Y. L. and Yazdi, Yasaman K.},
 title = {Spectral Spacetime Entropy for Quasifree Theories},
 year = {2026}, eprint = {2602.16782},
 note = {\href{https://arxiv.org/abs/2602.16782}{arXiv:2602.16782}}, archivePrefix = {arXiv}, primaryClass = {hep-th}
}

@article{CasiniHuertaReview,
 author = {Casini, Horacio and Huerta, Marina},
 title = {Entanglement entropy in free quantum field theory},
 journal = {J. Phys. A}, volume = {42}, pages = {504007}, year = {2009},
 eprint = {0905.2562},
 archivePrefix = {arXiv}, primaryClass = {hep-th}
}

@article{CasiniHuertaLectures,
 author = {Casini, Horacio and Huerta, Marina},
 title = {Lectures on entanglement in quantum field theory},
 journal = {PoS}, volume = {TASI2021}, pages = {002}, year = {2023},
 eprint = {2201.13310},
  archivePrefix = {arXiv}, primaryClass = {hep-th}
}

@article{GreenbergGFF,
 author = {Greenberg, O. W.},
 title = {Generalized Free Fields and Models of Local Field Theory},
 journal = {Annals Phys.}, volume = {16}, pages = {158--176}, year = {1961}
}

@article{DuetschRehren,
 author = {D{\"u}tsch, Michael and Rehren, Karl-Henning},
 title = {Generalized free fields and the {AdS--CFT} correspondence},
 journal = {Annales Henri Poincar{\'e}}, volume = {4}, pages = {\,},
 year = {2003}, eprint = {math-ph/0209035},
}

@article{RehrenAlgebraicHolography,
 author = {Rehren, Karl-Henning}, title = {Algebraic holography},
 journal = {Annales Henri Poincar{\'e}}, volume = {1}, pages = {\,},
 year = {2000}, eprint = {hep-th/9905179},
 archivePrefix = {arXiv}
}

@article{Garber,
 author = {Garber, W.-D.},
 title = {The connexion of duality and causal properties for generalized free fields},
 journal = {Commun. Math. Phys.}, volume = {42}, pages = {195--208}, year = {1975}
}

@article{BorchersTube,
 author = {Borchers, H.-J.},
 title = {{\"U}ber die {Vollst\"andigkeit} lorentzinvarianter {Felder} in einer zeitartigen {R\"ohre}},
 journal = {Nuovo Cim.}, volume = {19}, pages = {787--793}, year = {1961}
}

@article{ArakiTube,
 author = {Araki, Huzihiro}, title = {A generalization of {Borchers}' theorem},
 journal = {Helv. Phys. Acta}, volume = {36}, pages = {\,}, year = {1963}
}

@article{WittenAlgebras,
 author = {Witten, Edward},
 title = {Algebras, Regions, and Observers},
 journal = {Proc. Symp. Pure Math.}, volume = {107},  
 year = {2024},pages={\,}
}

@article{StrohmaierWittenTube,
 author = {Strohmaier, Alexander and Witten, Edward},
 title = {The Timelike Tube Theorem in Curved Spacetime},
 journal = {Commun. Math. Phys.}, volume = {405}, pages = {\,}, year = {2024},
 eprint = {2303.16380},
 archivePrefix = {arXiv}, primaryClass = {hep-th}
}

@article{HenningsonSfetsos,
 author = {Henningson, Mans and Sfetsos, Konstadinos},
 title = {Spinors and the {AdS/CFT} correspondence},
 journal = {Phys. Lett. B}, volume = {431}, pages = {63--68}, year = {1998},
 eprint = {hep-th/9803251},
archivePrefix = {arXiv}
}

@article{HKLL,
 author = {Hamilton, Alex and Kabat, Daniel N. and Lifschytz, Gilad and Lowe, David A.},
 title = {Holographic representation of local bulk operators},
 journal = {Phys. Rev. D}, volume = {74}, pages = {\,}, year = {2006},
 eprint = {hep-th/0606141},
}

@article{AgonCasiniGursoyPlanas,
 author = {Ag{\'o}n, Cesar A. and Casini, Horacio and G{\"u}rsoy, Umut and Planella Planas, Guim},
 title = {Mutual information from modular flow in {CFTs}},
 journal = {JHEP}, volume = {08}, pages = {176}, year = {2025},
 eprint = {2409.01406},
 archivePrefix = {arXiv}, primaryClass = {hep-th}
}

@article{AgonFaulkner,
 author = {Ag{\'o}n, Cesar and Faulkner, Thomas},
 title = {Quantum corrections to holographic mutual information},
 journal = {JHEP}, volume = {08}, pages = {118}, year = {2016},
 eprint = {1511.07462},
 archivePrefix = {arXiv}, primaryClass = {hep-th}
}

@article{CasiniTesteTorroba-MI,
 author = {Casini, Horacio and Test{\'e}, Eduardo and Torroba, Gonzalo},
 title = {Mutual information superadditivity and unitarity bounds},
 journal = {JHEP}, volume = {09}, pages = {046}, year = {2021},
 eprint = {2103.15847},
 archivePrefix = {arXiv}, primaryClass = {hep-th}
}

@article{BolliniGiambiagi,
 author = {Bollini, C. G. and Giambiagi, J. J.},
 title = {Arbitrary powers of {D'Alembertians} and the {Huygens'} principle},
 journal = {J. Math. Phys.}, volume = {34}, pages = {610--621}, year = {1993},
 doi = {10.1063/1.530263}
}

@article{BarciOxmanRocca,
 author = {Barci, D. G. and Oxman, L. E. and Rocca, M.},
 title = {Canonical quantization of nonlocal field equations},
 journal = {Int. J. Mod. Phys. A}, volume = {11}, pages = {2111--2126}, year = {1996},
 eprint = {hep-th/9503101},
 archivePrefix = {arXiv}
}

@article{Chai,
 author = {Chai, Noam and Chakraborty, Soumangsu and Goykhman, Mikhail and Sinha, Ritam},
 title = {Long-range fermions and critical dualities},
 journal = {JHEP}, volume = {01}, pages = {172}, year = {2022},
 note = {\href{https://arxiv.org/abs/2110.00020}{arXiv:2110.00020}}, archivePrefix = {arXiv}, primaryClass = {hep-th}
}

@article{BerthiereSolodukhin,
 author = {Berthiere, Clement and Solodukhin, Sergey N.},
 title = {Boundary effects in entanglement entropy},
 journal = {Nucl. Phys. B}, volume = {910}, pages = {823}, year = {2016},
 eprint = {1604.07571}, archivePrefix = {arXiv}, primaryClass = {hep-th}
}

@article{FursaevSolodukhin,
 author = {Fursaev, Dmitri V. and Solodukhin, Sergey N.},
 title = {Anomalies, entropy and boundaries},
 journal = {Phys. Rev. D}, volume = {93}, pages = {084021}, year = {2016},
 eprint = {1601.06418},
 archivePrefix = {arXiv}, primaryClass = {hep-th}
}

@article{CalabreseCardy,
 author = {Calabrese, Pasquale and Cardy, John},
 title = {Entanglement Entropy and Quantum Field Theory},
 journal = {J. Stat. Mech.}, volume = {2004}, pages = {P06002}, year = {2004},
 doi = {10.1088/1742-5468/2004/06/P06002}, eprint = {hep-th/0405152},
 archivePrefix = {arXiv}, primaryClass = {hep-th}
}

@article{licht1961two,
  author  = {Licht, A. L. and Toll, J. S.},
  title   = {Two-point function and generalized free fields},
  journal = {Il Nuovo Cimento (1955-1965)},
  year    = {1961},
  volume  = {21},
  pages   = {346--351}
}

@article{baumann1975field,
  author  = {Baumann, Klaus},
  title   = {When is a field theory a generalized free field?},
  journal = {Communications in Mathematical Physics},
  year    = {1975},
  volume  = {43},
  pages   = {221--223},
  doi     = {10.1007/BF02345021}
}

@article{haag1962postulates,
  author  = {Haag, R. and Schroer, B.},
  title   = {Postulates of Quantum Field Theory},
  journal = {Journal of Mathematical Physics},
  year    = {1962},
  volume  = {3},
  pages   = {248--256},
  doi     = {10.1063/1.1703797}
}

@book{coleman1988aspects,
  author    = {Coleman, Sidney},
  title     = {Aspects of Symmetry: Selected Erice Lectures},
  publisher = {Cambridge University Press},
  year      = {1985},
  doi       = {10.1017/CBO9780511565045}
}

@article{BenedettiCasiniMartinez,
  author  = {Benedetti, Valent{\'i}n and Casini, Horacio and Martinez, Pedro J.},
  title   = {Mutual information of generalized free fields},
  journal = {Physical Review D},
  year    = {2023},
  volume  = {107},
  pages   = {046003},
  doi     = {10.1103/PhysRevD.107.046003}
}

@article{CardyMI,
  author  = {Cardy, John},
  title   = {Some results on the mutual information of disjoint regions in higher dimensions},
  journal = {Journal of Physics A: Mathematical and Theoretical},
  year    = {2013},
  volume  = {46},
  pages   = {285402},
  doi     = {10.1088/1751-8113/46/28/285402}
}

@article{licht1965generalized,
  author  = {Licht, A. L.},
  title   = {A generalized asymptotic condition. {I}},
  journal = {Annals of Physics},
  year    = {1965},
  volume  = {34},
  number  = {1},
  pages   = {161--186},
  doi     = {10.1016/0003-4916(65)90044-8}
}

@article{yngvason1994note,
  author  = {Yngvason, Jakob},
  title   = {A note on essential duality},
  journal = {Letters in Mathematical Physics},
  year    = {1994},
  volume  = {31},
  number  = {2},
  pages   = {127--141},
  doi     = {10.1007/BF00750147}
}

@article{Doplicher:1984zz,
  author  = {Doplicher, Sergio and Longo, Roberto},
  title   = {Standard and split inclusions of von {N}eumann algebras},
  journal = {Inventiones Mathematicae},
  year    = {1984},
  volume  = {75},
  number  = {3},
  pages   = {493--536},
  doi     = {10.1007/BF01388641}
}

@article{maldacena1999large,
  author  = {Maldacena, Juan M.},
  title   = {The Large-{N} Limit of Superconformal Field Theories and Supergravity},
  journal = {International Journal of Theoretical Physics},
  year    = {1999},
  volume  = {38},
  number  = {4},
  pages   = {1113--1133},
  doi     = {10.1023/A:1026654312961}
}

@article{witten1998anti,
  author  = {Witten, Edward},
  title   = {{A}nti-de {S}itter space and holography},
  journal = {Advances in Theoretical and Mathematical Physics},
  year    = {1998},
  volume  = {2},
  number  = {2},
  pages   = {253--291},
  doi     = {10.4310/ATMP.1998.v2.n2.a2}
}
\end{document}